\documentclass[epj,nopacs]{svjour}
\usepackage{amsmath,amssymb}
\usepackage{upgreek}
\usepackage{graphicx}
\usepackage{multirow}
\usepackage{longtable}
\usepackage{comment}
\usepackage[dvipsnames]{xcolor}
\usepackage{xspace}
\usepackage[normalem]{ulem}
\usepackage{ragged2e}
\usepackage{booktabs}
\usepackage{cite}
\usepackage[colorlinks=true,linktocpage=true,linkcolor=blue,citecolor=blue,breaklinks=true]{hyperref}
\usepackage{xurl}
\usepackage{flushend}
\newcommand{\sqsn}{\ensuremath{\sqrt{s_{\mathrm{NN}}}}\xspace}
\newcommand{\sqs}{\ensuremath{\sqrt{s}}\xspace}
\newcommand{\pt}{\ensuremath{p_{\mathrm{T}}}\xspace}

\newcommand{\pta}{\ensuremath{p_{\mathrm{T}}^{\mathrm{assoc}}}\xspace}

\newcommand{\delphi}{\ensuremath{\Delta\varphi}\xspace}
\newcommand{\deleta}{\ensuremath{\Delta\eta}\xspace}
\newcommand{\bef}{\begin{figure}}
\newcommand{\eef}{\end{figure}}
\newcommand{\bc}{\begin{center}}
\newcommand{\ec}{\end{center}}

\newcommand{\be}{\begin{equation}}
\newcommand{\ee}{\end{equation}}
\newcommand{\bea}{\begin{eqnarray}}
\newcommand{\eea}{\end{eqnarray}}

\newcommand{\dz}{\ensuremath{\mathrm{D}^{0}}\xspace}

\newcommand{\pttD}{\ensuremath{p_{\mathrm{T}}^{\mathrm{D}^{0}}}\xspace}
\newcommand{\gev}{\ensuremath{\mathrm{GeV}}\xspace}
\newcommand{\gevc}{\ensuremath{\mathrm{GeV}/c}\xspace}
\newcommand{\tev}{\ensuremath{\mathrm{TeV}}\xspace}

\newcommand{\LcOverDz}{\ensuremath{\Uplambda_{\mathrm{c}}^{+}/\mathrm{D}^{0}}\xspace}
\newcommand{\Lc}{\ensuremath{\Uplambda_{\mathrm{c}}^{+}}\xspace}
\newcommand{\ptLc}{\ensuremath{p_{\mathrm{T}}^{\Uplambda_{\mathrm{c}}^{+}}}\xspace}

\begin{document}

\journalname{}
\renewcommand{\makeheadbox}{}
\title{Charm-Quark Dynamics in Small and Large Systems with JETSCAPE}
\author{Swapnesh Khade\thanks{Corresponding author: \email{swapneshkhade@gmail.com}}
\and Ayan Kumar Manna
\and Jyoti Patter
\and Ankhi Roy\thanks{\email{ankhi@iiti.ac.in}}}
\institute{Department of Physics, Indian Institute of Technology Indore, Simrol, Indore 453552, India}
\authorrunning{S. Khade et al.}
\titlerunning{Charm-Quark Dynamics with JETSCAPE}
\date{}

\abstract{We investigate charm-quark fragmentation and its medium modification through charm-hadron azimuthal correlations using the JETSCAPE framework. The \dz--hadron and \Lc--hadron azimuthal correlations, characterized by their associated yields and peak widths, are studied in pp collisions at $\sqs=13$~\tev using three different hadronization prescriptions: colored, colorless, and hybrid. The medium modification of \dz--hadron associated yields ($I_{\mathrm{AA}}$) is investigated in 0--10\% central Pb--Pb collisions at $\sqsn=5.02$~\tev using MATTER+LBT with colorless and hybrid hadronization. The predicted $I_{\mathrm{AA}}$ exhibits substantial dependence on trigger momentum, associated-particle momentum, and hadronization. For \dz triggers with $8<\pttD<50$~\gevc, the hybrid hadronization prescription predicts more than twice the near-side and more than three times the away-side $I_{\mathrm{AA}}$ values obtained with colorless hadronization in the lowest associated-particle momentum interval. In pp collisions, near-side correlations exhibit greater sensitivity to hadronization than away-side correlations, with associated yields and peak widths providing complementary constraints on string construction. None of the prescriptions reproduces the enhanced soft-particle yields measured for low-momentum charm-baryon triggers relative to charm-meson triggers. The calculated \LcOverDz production ratios underestimate the measurements in both pp and Pb--Pb collisions at 5.02~\tev, while the nuclear modification factors ($R_{\mathrm{AA}}$) exhibit substantial differences between hadronization prescriptions despite identical partonic energy-loss modeling. The predicted momentum dependence of $I_{\mathrm{AA}}$ highlights its potential to probe the medium-induced redistribution of particles accompanying charm hadrons. Its sensitivity to hadronization, particularly on the away side, reveals an additional source of model dependence in interpreting medium-induced modifications of heavy-flavor correlations.}

\maketitle
\pagestyle{plain}

\section{Introduction}

Owing to their large masses relative to the QCD scale, $m_c,m_b\gg\Lambda_{\mathrm{QCD}}$, charm and beauty quarks are predominantly produced in hard-scattering processes whose cross sections can be calculated in perturbative quantum chromodynamics (pQCD)~\cite{Frixione:1997ma,Norrbin:2000zc,Cacciari:2012ny,Cacciari:1998it,Mangano:1991jk}. Heavy quarks are produced early in the collision and subsequently undergo parton-shower evolution and hadronization~\cite{ALICE:2021aqk}. In nucleus--nucleus collisions, they can also interact with the quark--gluon plasma (QGP), making heavy-flavor hadrons sensitive to the evolution of the medium~\cite{Beraudo:2014boa,Andronic:2015wma,Moore:2004tg,Dokshitzer:2001zm}. Measurements in proton--proton (pp) collisions provide the reference needed to identify nuclear modifications~\cite{ALICE:2019fhe,ALICE:2019nxm,ALICE:2016yta}.

Charm-hadron transverse-momentum ($p_{\mathrm{T}}$) spectra constrain heavy-quark production and its subsequent evolution~\cite{ALICE:2017olh}. Their modification in nucleus--nucleus collisions is quantified by the nuclear modification factor, $R_{\mathrm{AA}}$. Deviations from unity may reflect nuclear modifications of the initial parton distributions~\cite{Eskola:2021nhw}, interactions with the QGP, and changes in hadronization. Measurements by STAR in Au--Au collisions and by ALICE and CMS in Pb--Pb collisions show substantial modifications of D-meson production, including suppression at intermediate and high $p_{\mathrm{T}}$~\cite{STAR:D0RAA2014,ALICE_D_PbPb,CMS:D0RAA2018,STAR:2018zdy,ALICE:2012ab}. Heavy-quark transport models incorporating collisional and radiative energy loss, together with fragmentation and/or coalescence, reproduce several features of the measured D-meson $R_{\mathrm{AA}}$~\cite{Beraudo:2014boa,ALICE_D_PbPb,Cao:2013ita,Cao:2015hia}. However, the resulting nuclear modification depends on both heavy-quark interactions with the medium and the subsequent hadronization mechanism~\cite{Rapp:2018qla,Zhao:2023nrz}.
ALICE has also measured the $R_{\mathrm{AA}}$ of prompt \Lc baryons in central and mid-central Pb--Pb collisions at $\sqsn=5.02$~\tev. The results suggest a possible species dependence of charm-hadron suppression at intermediate $p_{\mathrm T}$, while the measured nuclear modification factors are compatible within uncertainties at high $p_{\mathrm T}$~\cite{ALICE:2023LcPbPb}. CMS has reported an inclusive \Lc $R_{\mathrm{AA}}$ measurement for $10<p_{\mathrm T}<20$~\gevc as a function of collision centrality~\cite{CMS:Lc2020}. These measurements motivate assessing whether a common framework can describe the nuclear modification of both charm mesons and baryons.

The charm-baryon-to-meson ratio, $\Uplambda_{\mathrm{c}}^{+}/\mathrm{D}^{0}$, probes the relative probability for charm quarks to hadronize into baryons and mesons~\cite{ALICE:2021rzj}. ALICE measurements in pp and p--Pb collisions show a substantially larger ratio than expected from fragmentation fractions determined in $e^{+}e^{-}$ and $ep$ collisions, demonstrating that the conventional assumption of universal charm fragmentation is insufficient for these systems~\cite{ALICE:LcPpPb2021,ALICE:2021dhb,ALICE:2017thy,Lisovyi:2015uqa,ZEUS:2013fws,ALICE:2023sgl}. A substantial $\Uplambda_{\mathrm{c}}/\mathrm{D}^{0}$ ratio has also been measured by STAR in Au--Au collisions~\cite{STAR:LcAuAu2020}, while CMS has measured it in pp and Pb--Pb collisions at the LHC~\cite{CMS:Lc2020,CMS:2023frs}. In central Pb--Pb collisions, ALICE observes an enhanced $p_{\mathrm{T}}$-differential $\Uplambda_{\mathrm{c}}^{+}/\mathrm{D}^{0}$ ratio relative to pp at intermediate $p_{\mathrm{T}}$, although the $p_{\mathrm{T}}$-integrated ratios are compatible within uncertainties~\cite{ALICE:2023LcPbPb}. Thus, the momentum dependence and collision-system dependence of charm-hadron composition provide constraints distinct from inclusive D-meson suppression~\cite{ALICE:2021npz}.

Several mechanisms have been proposed to explain enhanced charm-baryon production. Coalescence of charm quarks with nearby light quarks can modify both the momentum spectra and relative hadron yields in heavy-ion collisions~\cite{Greco:2004,Oh:2009,Plumari:2018,Beraudo:2022dpz}. Calculations including additional excited charm-baryon states can also enhance the ground-state $\Uplambda_{\mathrm{c}}^{+}$ yield through their decays~\cite{HeRapp:2020,He:2019tik}. In pp collisions, beyond-leading-color string reconnection provides an alternative mechanism for changing baryon production~\cite{Christiansen:2015yqa,Bierlich:2015rha}. These approaches improve the description of different aspects of charm-hadron production, but their performance depends on the collision system, kinematic selection, and model assumptions~\cite{Minissale:2020bif}. Simultaneous comparisons of D-meson nuclear modification and charm-baryon-to-meson production ratios are therefore important tests of the modeling of charm evolution and hadronization.

Single-particle observables provide important constraints on heavy-quark production, energy loss, and hadronization. Azimuthal correlations between a heavy-flavor trigger hadron and associated charged particles provide complementary information on the angular and momentum distributions of particles accompanying the heavy-flavor hadron, without requiring full jet reconstruction~\cite{ALICE:2019oyn,ALICE:2021kpy,ALICE:2016clc}. The relative angle, $\Delta\varphi=\varphi_{\mathrm{trig}}-\varphi_{\mathrm{assoc}}$, exhibits a near-side (NS) peak around zero and an away-side (AS) peak around $\pi$, associated predominantly with the trigger-side and recoiling parton systems, respectively. Their yields and widths constrain shower evolution and hadronization~\cite{ALICE:2022phr,ALICE:2022mur} in addition to heavy-quark production. In pp collisions at $\sqrt{s}=13$~TeV, PYTHIA~8~\cite{Bierlich:2022} and POWHEG+PYTHIA~8~\cite{Nason:2004rx,Frixione:2007nw} provide the best overall description of the measured D-meson--hadron correlations among the event generators tested by ALICE~\cite{ALICE:2021kpy}. The corresponding $\Uplambda_{\mathrm{c}}^{+}$--hadron measurements suggest enhanced soft associated-particle yields for baryon triggers at low trigger $p_{\mathrm{T}}$, which are underestimated by several generator configurations~\cite{ALICE:2025LambdaC}. These comparisons motivate testing alternative hadronization prescriptions without attributing the observed differences to a unique microscopic mechanism~\cite{ALICE:2023jgm}.

In heavy-ion collisions, azimuthal correlations provide insights into the medium-induced modifications of particle production associated with heavy-flavor hadrons~\cite{STAR:2019qbf}. Earlier calculations within the POWLANG transport framework investigated medium modifications of heavy-flavor azimuthal correlations, including correlations between D mesons and associated charged particles, demonstrating their sensitivity to heavy-quark transport and in-medium hadronization~\cite{Beraudo:2014boa}. The ratio $I_{\mathrm{AA}}$ compares the per-trigger associated yield in nucleus--nucleus collisions with the corresponding pp yield for matched kinematic selections, separately on the near and away sides~\cite{ALICE:2011gpa,ALICE:2016gso}. Unlike $R_{\mathrm{AA}}$, which quantifies inclusive-hadron production, $I_{\mathrm{AA}}$ probes the particle yield conditional on a selected trigger. The dependence of $I_{\mathrm{AA}}$ on trigger- and associated-particle momenta provides information on the medium modification of particle production on the trigger and recoil sides. In particular, the away-side $I_{\mathrm{AA}}$ is sensitive to modifications of the recoiling parton shower~\cite{CMS:2016qnj}. ALICE has measured medium modifications of heavy-flavor-decay-electron--hadron correlations in Pb--Pb collisions~\cite{ALICE:HFeIAA2026}. The present $\mathrm{D}^{0}$--hadron $I_{\mathrm{AA}}$ calculations provide predictions for prompt $\mathrm{D}^{0}$ triggers but cannot be directly compared with electron--hadron measurements due to the different trigger particles.

In this work, we use Jet Energy-loss Tomography with a Statistically and Computationally Advanced Program Envelope (JETSCAPE)~\cite{Putschke:2019,Kumar:2019} to investigate charm-quark fragmentation and its medium modification through charm-hadron azimuthal correlations. We study the near-side and away-side associated yields and peak widths of \dz--hadron and \Lc--hadron correlations in pp collisions at $\sqs=13$~\tev using three hadronization prescriptions: colored, colorless, and hybrid. Building on earlier JETSCAPE studies of multistage charm-quark energy loss~\cite{Fan:2022}, we present differential predictions of \dz--hadron $I_{\mathrm{AA}}$ in Pb--Pb collisions at $\sqsn=5.02$~\tev to investigate the dependence of medium-modified correlations on trigger momentum, associated-particle momentum, and hadronization.

The Pb--Pb calculations employ the Modular All Twist Transverse-scattering Elastic-drag and Radiation (MATTER) high-virtuality shower coupled to Linear Boltzmann Transport (LBT) in a hydrodynamically evolving medium~\cite{Majumder:2013,Cao:2016,Fan:2022,JETSCAPE:2022jer,Park:2019sdn}. The comparison of colorless and hybrid hadronization within the same partonic energy-loss framework allows us to investigate the hadronization dependence of medium-modified correlations. Complementary investigations of the \LcOverDz production ratio in pp and Pb--Pb collisions, together with the nuclear modification factors of \dz and \Lc and their ratio, provide additional constraints on charm-hadron formation and suppression. The combined study of these observables enables us to investigate how hadronization influences the interpretation of heavy-quark energy loss and medium-modified particle production~\cite{ALICE:2024gqr}.

\section{Event generation and methodology}
\label{section2}

We simulate pp collisions at $\sqs=5.02$ and $13$~\tev and Pb--Pb
collisions at $\sqsn=5.02$~\tev using the JETSCAPE framework~\cite{Putschke:2019, Kumar:2019}.
The $5.02$~\tev pp calculations provide the reference for
the Pb--Pb production observables and for the \dz--hadron
$I_{\mathrm{AA}}$ correlations, while the $13$~\tev pp sample
is used for comparisons of charm-hadron correlations with ALICE pp data.
The Pb--Pb calculations investigate medium modifications of
heavy-flavor observables in a hydrodynamically evolving medium. The observables
are compared with the corresponding ALICE measurements.

Hard scatterings are generated using PYTHIAGUN with
PYTHIA~8~\cite{Bierlich:2022}. Charm-pair production is enabled through
$gg\to c\bar c$ (\texttt{HardQCD:gg2ccbar = on}) and
$q\bar q\to c\bar c$ (\texttt{HardQCD:qqbar2ccbar = on}).
Only flavor-creation channels are enabled in the hard scattering;
additional $c\bar c$ pairs can arise from $g\to c\bar c$
splittings during MATTER shower evolution, while flavor-excitation
processes are not explicitly included.
Hard-scattering events are generated in five intervals of the transverse
momentum of the outgoing partons in the underlying hard-scattering process
($\hat{p}_{\mathrm T}$): $2$--$10$, $10$--$20$, $20$--$30$, $30$--$50$,
and $50$--$100$~\gevc. This approach improves the statistical precision of
the calculations at high transverse momenta, where the production cross
sections are small.
Initial-state radiation and multiparton interactions are enabled~\cite{Sjostrand:2014zea}.
PYTHIA final-state radiation is disabled in the pp PYTHIAGUN
configurations. In pp collisions, parton-shower evolution is modeled using MATTER~\cite{Majumder:2013} in vacuum.
In Pb--Pb collisions, MATTER governs the evolution of partons at high
virtualities ($Q>Q_0$), while their subsequent evolution at lower
virtualities ($Q<Q_0$) is described by LBT~\cite{Cao:2016}, with the
switching virtuality set to $Q_0=2.0$~\gev.

We consider three hadronization prescriptions. Colored
hadronization retains the shower color connections to construct
strings, supplemented with remnant partons when needed, and uses
PYTHIA~8 Lund fragmentation~\cite{Kumar:2019,Andersson:1983ia}. Colorless hadronization discards the
original color connections and reconstructs strings from the final
partons before Lund fragmentation~\cite{Kumar:2019}. Hybrid hadronization allows
quark recombination into mesons and baryons based on phase-space
proximity, followed by string fragmentation of the remaining partons~\cite{Han:2016uhh, Kumar:2019,JETSCAPE:2025wjn}.
All three prescriptions are compared in the pp correlation analysis.
For the in-medium MATTER+LBT setup, only colorless and hybrid
hadronization are considered; colored hadronization is not used
for the Pb--Pb results.

For Pb--Pb collisions, event-by-event initial conditions are generated using TRENTo~\cite{Moreland:2015}, followed by free-streaming pre-equilibrium evolution~\cite{Liu:2015} until $\tau=0.5$~fm/$c$ and MUSIC hydrodynamics~\cite{Schenke:2010,Schenke:2010rr} with a freeze-out temperature of $T_{\mathrm{fo}}=0.15$~\gev. The analysis is restricted to the $0$--$10\%$ most central collisions, classified using TRENTo. Hard-parton production points are sampled according to the binary-collision distribution~\cite{Miller:2007ri}, and jet-energy-loss evolution begins at $\tau=0.6$~fm/$c$. Partons propagate through the evolving medium using MATTER at high virtuality and LBT~\cite{Cao:2016} below the switching scale $Q_0=2.0$~\gev. Recoil partons are retained in the colorless-hadronization input. The hydrodynamic soft sector provides the evolving medium background but is not hadronized. Consequently, the final-state hadron sample contains only contributions from the simulated hard sector. The simulation setup is summarized in Table~\ref{tab:simulation_setup}.

\begin{table}[ht]
\caption{Overview of the event-generation and medium-evolution
settings used in the calculations.}
\label{tab:simulation_setup}
\begin{tabular}{@{}p{0.42\columnwidth}@{\hspace{0.6em}}p{0.53\columnwidth}@{}}
\toprule
Collision systems & pp; Pb--Pb \\
Energies & pp: $5.02$, $13$~\tev; Pb--Pb: $5.02$~\tev \\
Hard scattering & PYTHIAGUN (PYTHIA~8) \\
Charm channels & $gg\to c\bar c$, $q\bar q\to c\bar c$ \\
Shower / transport & MATTER (pp); MATTER+LBT (Pb--Pb) \\
Switching virtuality & $Q_0=2.0$~\gev \\
Pb--Pb background & TRENTo + free streaming + MUSIC \\
Pb--Pb centrality & $0$--$10\%$ \\
Hadronization (pp) & Colored; colorless; hybrid \\
Hadronization (Pb--Pb) & Colorless; hybrid \\
Medium recoil & Enabled \\
\bottomrule
\end{tabular}
\end{table}

\begin{figure*}[!tp]
    \centering
    \includegraphics[width=0.95\linewidth]{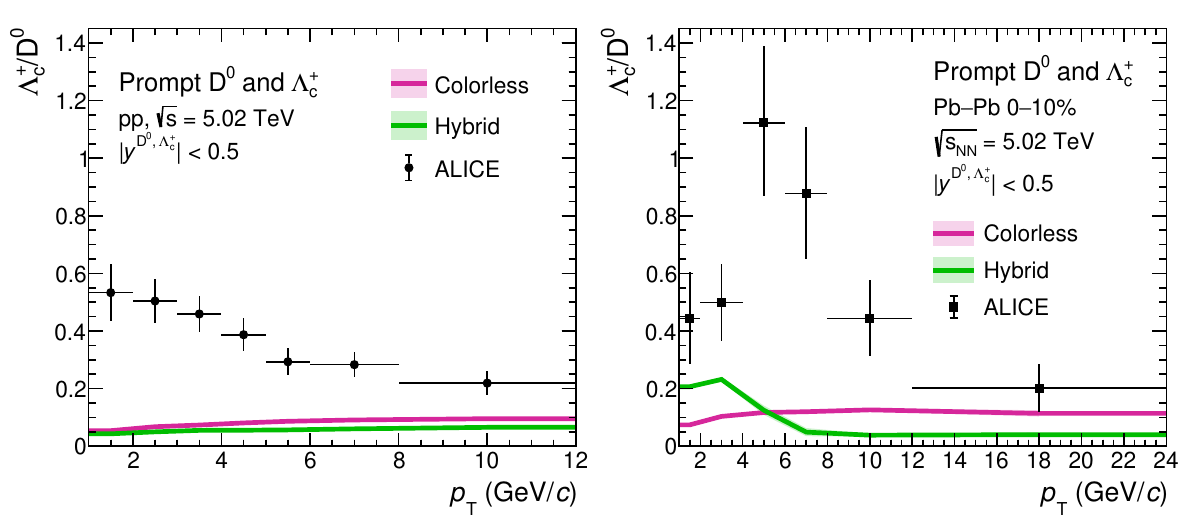}
    \caption{Prompt \LcOverDz production ratio versus \pt in pp (left) and 0--10\% central Pb--Pb (right) collisions at $\sqs=5.02$~\tev and $\sqsn=5.02$~\tev, respectively. JETSCAPE calculations with colorless and hybrid hadronization are compared with ALICE measurements~\cite{ALICE:LcPpPb2021,ALICE:2023LcPbPb}.}
    \label{fig:lcd0_pp_pbpb}
\end{figure*}

The production observables are calculated for prompt \dz mesons
and \Lc baryons, i.e.\ charm hadrons not originating from beauty-hadron
decays, following the ALICE definition~\cite{ALICE:2023LcPbPb,ALICE_D_PbPb,ALICE:2021mgk}.
Since only $c\bar{c}$ hard production is simulated, beauty-hadron
feed-down is absent in the present setup.
For each collision system, the charm-baryon-to-meson ratio at
midrapidity ($|y|<0.5$) is defined from the differential yields as
\begin{equation}
\LcOverDz(p_{\mathrm T}) =
\frac{dN^{\Lc}/dp_{\mathrm T}}{dN^{\dz}/dp_{\mathrm T}}.
\label{eq:lc_d0_ratio}
\end{equation}

The nuclear modification factors of \dz and \Lc are calculated
from the $\hat p_{\mathrm T}$-binned spectra using the
cross-section-weighted prescription of
Ref.~\cite{Fan:2022}:
\begin{equation}
R_{\mathrm{AA}}^{\dz,\Lc}(p_{\mathrm{T}})=
\frac{
\displaystyle\sum_{\ell}\hat{\sigma}_{\ell}
\frac{dN_{\mathrm{PbPb},\ell}^{\dz,\Lc}}{dp_{\mathrm{T}}}
}{
\displaystyle\sum_{\ell}\hat{\sigma}_{\ell}
\frac{dN_{\mathrm{pp},\ell}^{\dz,\Lc}}{dp_{\mathrm{T}}}
}.
\label{eq:RAA_weighted}
\end{equation}
Here, $\ell$ labels the hard-scattering interval,
$\hat{\sigma}_{\ell}$ is the corresponding PYTHIA cross section,
and $dN_{\mathrm{PbPb(pp)},\ell}^{\dz,\Lc}/dp_{\mathrm T}$
is the hadron spectrum per generated hard scattering in that interval.
The same hard-scattering normalization is used for the Pb--Pb
and pp calculations. Following Ref.~\cite{Fan:2022},
no explicit $N_{\mathrm{coll}}$ or $T_{\mathrm{AA}}$
factor is applied: the weighted spectra are normalized
per simulated hard scattering rather than per minimum-bias
nuclear collision. The pp reference uses MATTER vacuum shower evolution.
The relative modification of baryon and meson production is
characterized by the double ratio
\begin{equation}
\frac{R_{\mathrm{AA}}^{\Lc}(p_{\mathrm T})}
{R_{\mathrm{AA}}^{\dz}(p_{\mathrm T})}
=\frac{\left(\LcOverDz\right)_{\mathrm{PbPb}}}
{\left(\LcOverDz\right)_{\mathrm{pp}}}.
\label{eq:raa_double_ratio}
\end{equation}
 
The observables are constructed from generator-level final-state
hadrons, without detector reconstruction or efficiency corrections.
For the correlation analysis, \dz and \Lc trigger particles
are selected within $|y_{\mathrm{trig}}|<0.5$ and associated
charged hadrons within $|\eta_{\mathrm{assoc}}|<0.8$.
Pairs satisfy $|\deleta|<1$. The \dz trigger intervals are
$3$--$5$, $5$--$8$, $8$--$16$, and $16$--$24$~\gevc;
for \Lc triggers, the intervals are $3$--$5$, $5$--$8$,
and $8$--$16$~\gevc. For the Pb--Pb $I_{\mathrm{AA}}$
study the \dz trigger intervals are $3$--$5$, $5$--$8$,
and $8$--$50$~\gevc. The last interval is used to explore
correlation modifications at high trigger momentum.
The associated-particle bins have edges
$0.3$, $1$, $2$, $3$, $4$, $5$, $6$, and $7$~\gevc.
No associated particles below $0.3$~\gevc enter the analysis.
Hadron decays were disabled in the correlation simulations
to exclude decay daughters, including soft pions from excited
charm-hadron decays, from the analyzed particle sample.
Consequently, \dz and \Lc daughters from these decays
are also absent from the trigger sample.
For the pp comparison with ALICE, associated-particle selections include
$\pta>0.3$~\gevc and the differential intervals
$0.3$--$1$, $1$--$2$, and $2$--$3$~\gevc,
as appropriate for the corresponding measurement~\cite{ALICE:2021kpy, ALICE:2025LambdaC}. For comparison of baryon- and meson-triggered correlations,
we construct associated-yield and peak-width ratios using the
corresponding \Lc and \dz quantities for matched trigger and
associated-particle selections.
The ALICE \Lc-to-D-meson correlation ratios employ an average
D-meson reference~\cite{ALICE:2025LambdaC}, which differs from the
\dz-only reference used for our model ratios.

The correlation distributions are fitted with a constant
baseline $b$, a generalized Gaussian for the NS peak, and a
Gaussian for the AS peak, following the functional form used
by ALICE~\cite{ALICE:2021kpy}:
\begin{equation}
\label{eq:correlation_fit}
\begin{aligned}
f(\Delta\varphi) &= b \\
&\quad+\frac{Y_{\mathrm{NS}}\beta_{\mathrm{NS}}}
{2\alpha\Gamma(1/\beta_{\mathrm{NS}})}
\exp\left[-\left(\frac{|\Delta\varphi|}{\alpha}\right)^{\beta_{\mathrm{NS}}}\right]
\\
&\quad+
\frac{Y_{\mathrm{AS}}}{\sqrt{2\pi}\sigma_{\mathrm{AS}}}
\exp\left[-\frac{(\Delta\varphi-\pi)^2}{2\sigma_{\mathrm{AS}}^2}\right].
\end{aligned}
\end{equation}
The quantities $Y_{\mathrm{NS}}$ and $Y_{\mathrm{AS}}$
are the normalization parameters of the fitted peak functions.
The NS peak width is given by
$\sigma_{\mathrm{NS}}=\alpha\sqrt{\Gamma(3/\beta_{\mathrm{NS}})/
\Gamma(1/\beta_{\mathrm{NS}})}$, while $\sigma_{\mathrm{AS}}$
is the AS peak width. The parameter $\beta_{\mathrm{NS}}$
controls the NS peak shape.
The correlation distributions are folded by averaging symmetric bins,
following the folding convention used by ALICE~\cite{ALICE:2021kpy,ALICE:2019oyn}.
The baseline-subtracted associated yields are obtained by integrating
the respective fitted NS and AS peak components.

The modification of per-trigger associated yields in Pb--Pb
relative to pp is quantified separately for the NS and AS~\cite{ALICE:HFeIAA2026}
using
\begin{equation}
I_{\mathrm{AA}}^{\mathrm{NS(AS)}} =
\frac{Y_{\mathrm{NS(AS)}}^{\mathrm{PbPb}}}
{Y_{\mathrm{NS(AS)}}^{\mathrm{pp}}}.
\label{eq:IAA}
\end{equation}
Here, both yields use identical trigger- and associated-particle
transverse-momentum selections and the same hadronization prescription
for the Pb--Pb and pp systems. Changes in the fitted peak widths
provide a complementary measure of the correlation shape.
JETSCAPE uncertainty bands, where shown, are statistical.

\begin{figure*}[!tp]
    \centering
    \includegraphics[width=0.95\linewidth]{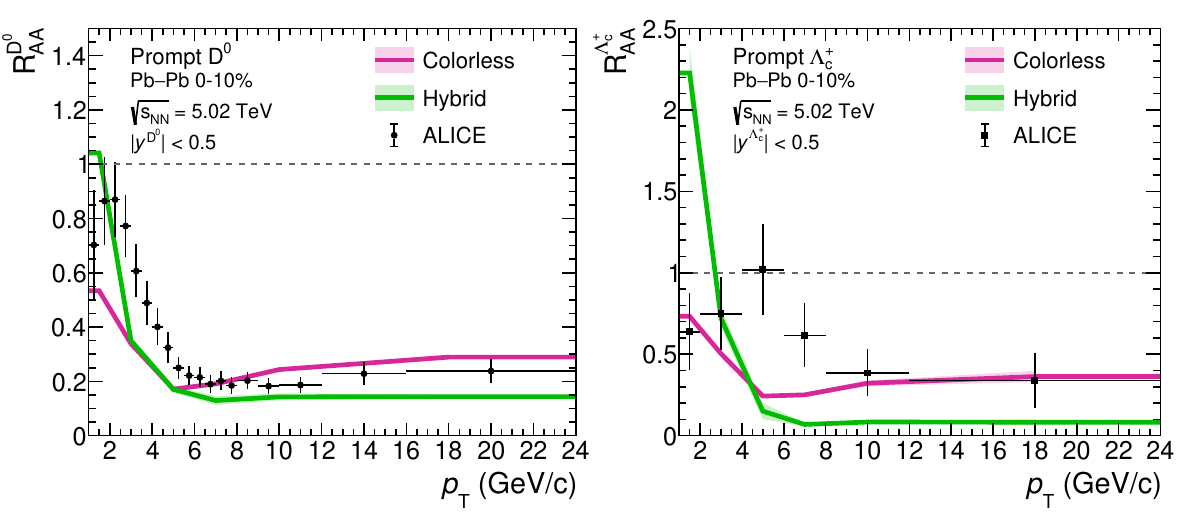}
    \caption{Nuclear modification factors of prompt \dz mesons (left) and \Lc baryons (right) versus \pt in 0--10\% central Pb--Pb collisions at $\sqsn=5.02$~\tev. JETSCAPE calculations with colorless and hybrid hadronization are compared with ALICE measurements~\cite{ALICE_D_PbPb,ALICE:2023LcPbPb}.}
    \label{fig:d0_lc_raa}
\end{figure*}

\section{Results}
\label{section3}
\subsection{Charm-hadron production in pp and Pb--Pb collisions}
\label{subsec:charm_production}

\subsubsection{\texorpdfstring{\LcOverDz}{Lambda-c/D0} production ratio}
\label{subsubsec:lcd0_pp_pbpb}

Figure~\ref{fig:lcd0_pp_pbpb} shows the prompt \LcOverDz\ ratio in pp and 0--10\% central Pb--Pb collisions at 5.02~TeV. The results obtained with the colorless and hybrid hadronization prescriptions are compared with the corresponding ALICE measurements~\cite{ALICE:LcPpPb2021,ALICE:2023LcPbPb}. The shaded bands represent the statistical uncertainties of the simulations.

In pp collisions, both hadronization prescriptions give a small, weakly \pt-dependent \LcOverDz\ ratio. The colorless result increases from approximately 0.05 at low \pt\ to about 0.09 at higher \pt, while the hybrid result remains lower, at approximately 0.04--0.06. Neither prescription reproduces the magnitude or the decreasing transverse-momentum dependence of the ALICE measurement. This shows that the present JETSCAPE implementation does not reproduce the charm-baryon enhancement observed in pp collisions.

In Pb--Pb collisions, the colorless calculation predicts a moderate increase in the \LcOverDz ratio relative to its pp baseline, reaching approximately 0.1--0.13 over most of the measured \pt range. The hybrid calculation produces a larger ratio below approximately 4~\gevc, reaching values close to 0.2, but decreases rapidly with increasing \pt and falls below the colorless result above approximately 5~\gevc. Both calculations underestimate the measured ratio over most of the available range. The different \pt dependence of the two prescriptions indicates sensitivity to the hadronization treatment. However, neither prescription simultaneously reproduces the pp baseline and the measured Pb--Pb ratio.

\subsubsection{Nuclear modification factors}
\label{subsubsec:charm_hadron_raa}

The medium modification of the individual charm-hadron yields is quantified using the nuclear modification factors of \dz mesons and \Lc baryons, calculated according to Eq.~\eqref{eq:RAA_weighted}. The same prompt definition and hadronization prescription are used for the pp reference and the Pb--Pb calculation. Figure~\ref{fig:d0_lc_raa} shows the resulting nuclear modification factors in 0--10\% central Pb--Pb collisions.

Both hadronization prescriptions produce a pronounced suppression of \dz-meson production at intermediate and high \pt. The colorless result decreases to approximately 0.2 around 5--7~\gevc and subsequently rises gradually toward approximately 0.3 at high \pt. It provides a reasonable qualitative description of the measured suppression above approximately 5~\gevc, although the calculated decrease occurs more rapidly at lower transverse momentum.

The hybrid \dz result exhibits a considerably steeper decrease. After approaching unity at low \pt, it falls to approximately 0.15 around 5~\gevc and remains close to 0.1--0.15 at larger transverse momentum. The hybrid calculation, therefore, predicts stronger high-\pt suppression than indicated by the data.

Although both calculations employ the same MATTER+LBT partonic evolution,
the hybrid \dz $R_{\mathrm{AA}}$ is substantially below the colorless
result at intermediate and high \pt (approximately $0.13$ compared
with $0.29$ above $10$~\gevc). This difference reflects the sensitivity
of the final charm-hadron spectra to the hadronization prescription~\cite{Zhao:2023nrz}.
In hybrid hadronization, shower-parton recombination competes with
string fragmentation, modifying the momentum distribution and relative
production of charm-hadron species. Since hadronization acts on
vacuum-evolved partons in pp collisions and medium-modified partons
in Pb--Pb collisions, its effects on the final \dz spectra need not
cancel in the nuclear modification factor.

A stronger dependence on the hadronization prescription is observed for \Lc baryons. The colorless result gives an $R_{\mathrm{AA}}^{\Lc}$ of approximately 0.6--0.7 at low \pt, decreases to about 0.25 around 5~\gevc, and then rises gradually toward higher transverse momentum. Although the qualitative evolution is similar to that of the measured points, the calculation underestimates the \Lc yield, particularly in the intermediate-\pt region.

The hybrid calculation produces a pronounced low-\pt enhancement, with $R_{\mathrm{AA}}^{\Lc}$ exceeding unity in the low-momentum region. It then decreases sharply and reaches values close to 0.1 above approximately 6~\gevc. Consequently, the hybrid prescription does not reproduce the broad intermediate-\pt enhancement suggested by the measurement. 

\begin{figure}[!tbp]
    \centering
    \includegraphics[width=0.95\linewidth]{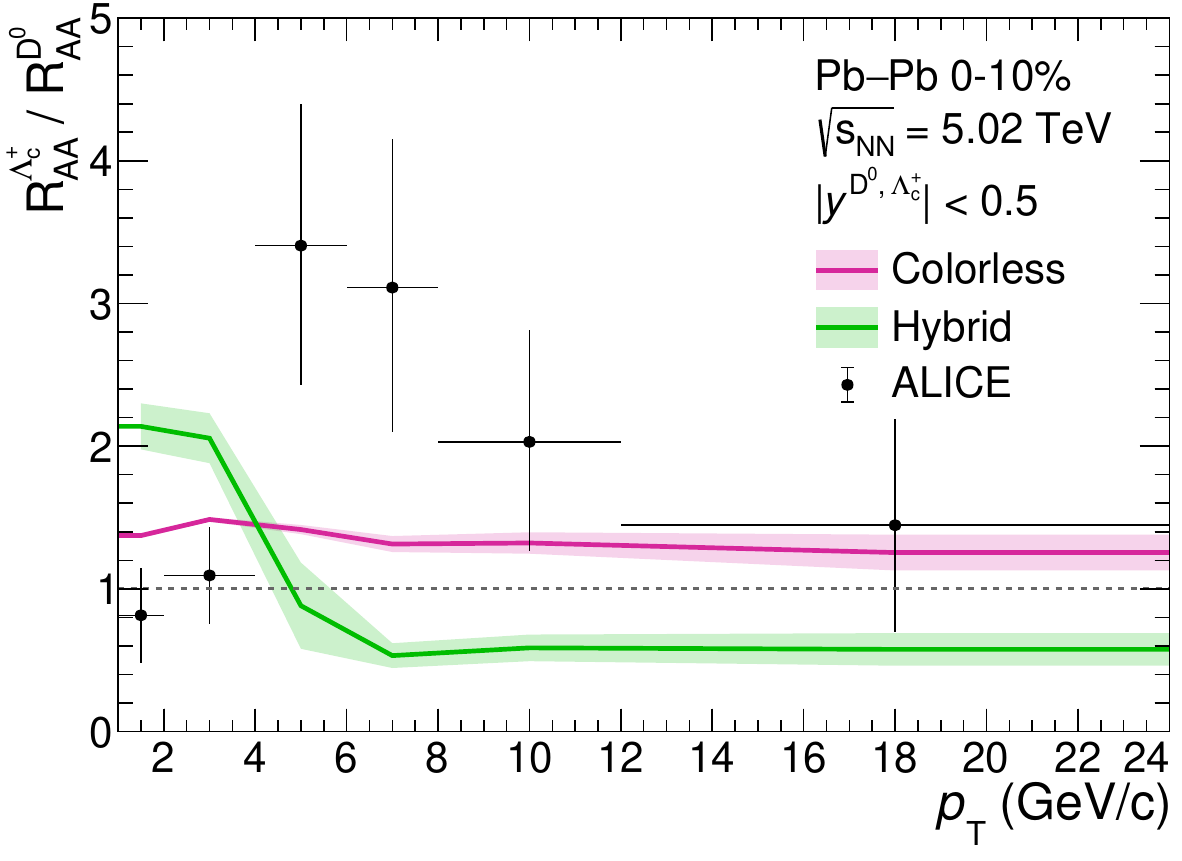}
    \caption{Ratio of the nuclear modification factors of prompt \Lc baryons and \dz mesons, $R_{\mathrm{AA}}^{\Lc}/R_{\mathrm{AA}}^{\dz}$, versus \pt in 0--10\% central Pb--Pb collisions at $\sqsn=5.02$~\tev. JETSCAPE calculations with colorless and hybrid hadronization are compared with ALICE measurements~\cite{ALICE:2023LcPbPb}.}
    \label{fig:lc_d0_raa_ratio}
\end{figure}

The relative medium modification of charm-baryon and charm-meson production is further examined using the double ratio $R_{\mathrm{AA}}^{\Uplambda_{\mathrm{c}}^{+}}/R_{\mathrm{AA}}^{\mathrm{D}^{0}}$. For identical kinematic selections and production definitions, this quantity is equivalent to the ratio of \LcOverDz\ in Pb--Pb and pp collisions. Figure~\ref{fig:lc_d0_raa_ratio} shows the calculated double ratio together with the ALICE measurement.

The colorless calculation gives a double ratio moderately above unity over the full transverse-momentum range, with values of approximately 1.3--1.5. This indicates that \Lc production is relatively less suppressed than \dz production compared with the corresponding pp baselines. However, the predicted enhancement is smaller than the central values of the ALICE measurement in the intermediate-\pt region.

The hybrid calculation predicts a double ratio above two at low \pt, followed by a rapid decrease below unity around 5~\gevc. At larger transverse momentum, the ratio remains close to 0.5--0.6, implying a stronger relative suppression of \Lc baryons than of \dz mesons. This behavior is opposite to the enhancement suggested by the measured central values at intermediate \pt, although the experimental uncertainties are sizable.

Taken together, the \LcOverDz, $R_{\mathrm{AA}}$, and double-ratio results show that the present JETSCAPE configurations reproduce some qualitative features of charm-hadron suppression but do not provide a simultaneous description of charm-meson and charm-baryon production. The charm-baryon deficit is already present in the pp reference. In Pb--Pb collisions, the colorless prescription produces only a moderate relative enhancement, while the hybrid prescription generates a low-\pt enhancement followed by excessive suppression at intermediate and high \pt. A more complete description may require additional mechanisms for charm-baryon formation, including modified color topologies~\cite{Christiansen:2015yqa}, contributions from a broader spectrum of excited charm-baryon states~\cite{He:2019tik,HeRapp:2020}, or explicit recombination of charm quarks with thermal partons~\cite{Plumari:2018,HeRapp:2020}.

\subsection{Charm-hadron correlations in pp collisions}

\subsubsection{Charm fragmentation in pp: \texorpdfstring{\dz--h}{D0-h}}

\begin{figure*}[!tp]
    \centering
    \includegraphics[width=0.95\linewidth]{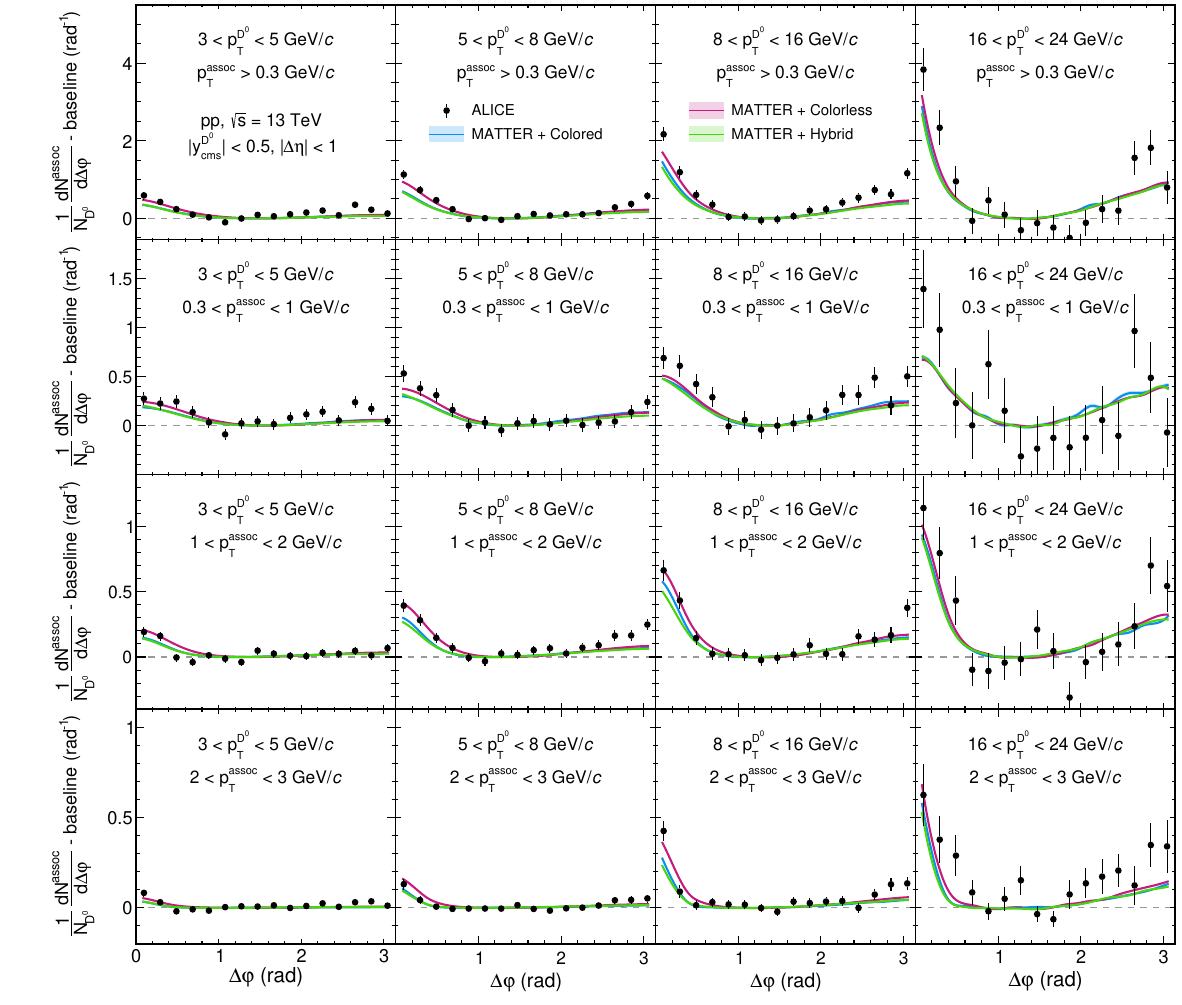}
    \caption{Baseline-subtracted per-trigger \dz--hadron azimuthal correlations in pp collisions at $\sqs=13$~\tev for the indicated \pttD and \pta intervals. JETSCAPE calculations with colored, colorless and hybrid hadronization are compared with ALICE measurements~\cite{ALICE:2021kpy}.}
    \label{fig:Dh_pp}
\end{figure*}

\begin{figure*}[!tp]
    \centering
    \includegraphics[width=0.95\linewidth]{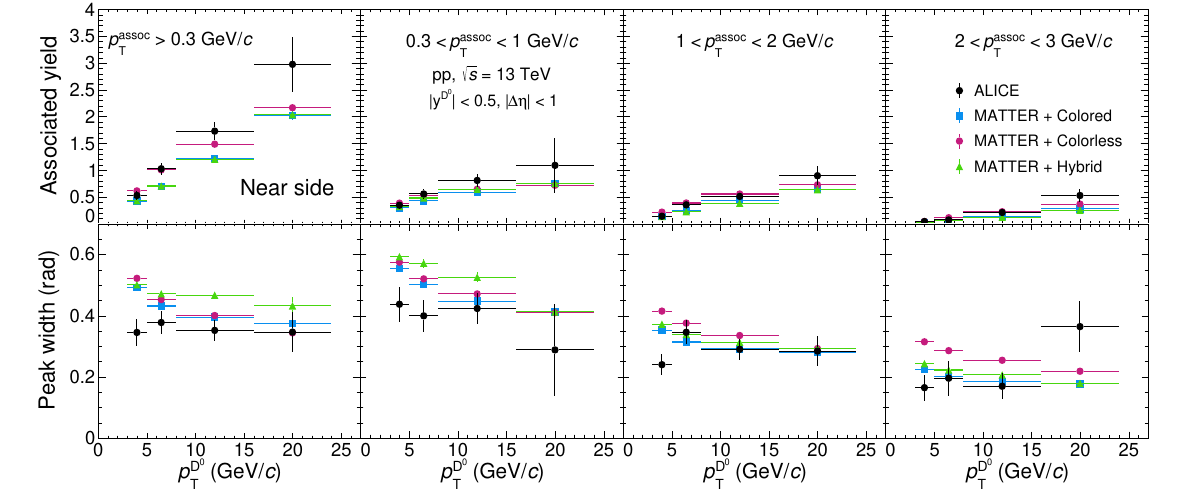}
    \caption{Near-side associated yields (top) and peak widths (bottom) of \dz--hadron correlations versus \pttD in pp collisions at $\sqs=13$~\tev for the indicated \pta selections. JETSCAPE calculations with colored, colorless and hybrid hadronization are compared with ALICE measurements~\cite{ALICE:2021kpy}.}
    \label{fig:Dh_pp_ns}
\end{figure*}

\begin{figure*}[!tp]
    \centering
    \includegraphics[width=0.95\linewidth]{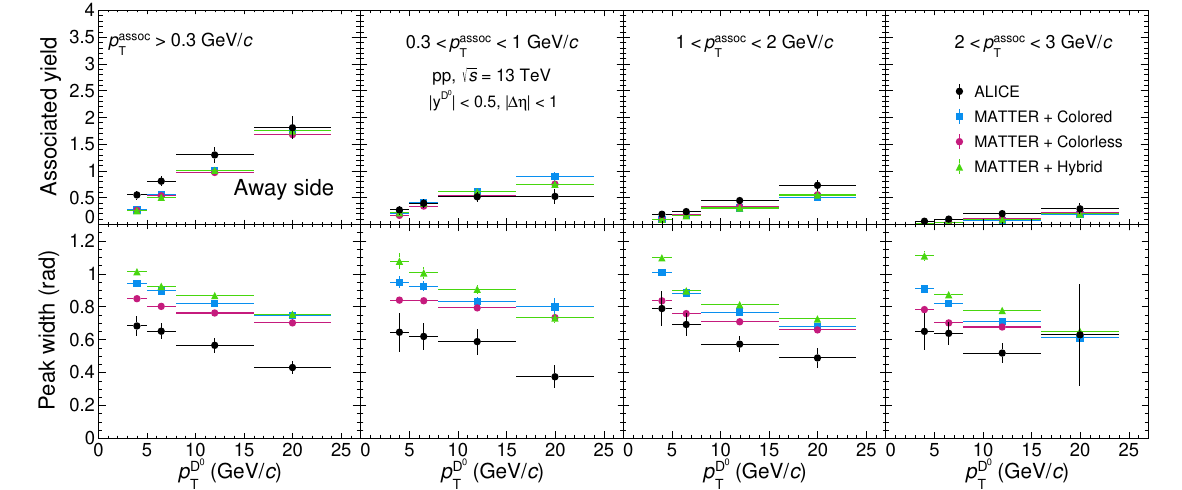}
    \caption{Away-side associated yields (top) and peak widths (bottom) of \dz--hadron correlations versus \pttD in pp collisions at $\sqs=13$~\tev for the indicated \pta selections. JETSCAPE calculations with colored, colorless and hybrid hadronization are compared with ALICE measurements~\cite{ALICE:2021kpy}.}
    \label{fig:Dh_pp_as}
\end{figure*}

The baseline-subtracted \dz--hadron correlation distributions, shown in Figure~\ref{fig:Dh_pp}, exhibit a stronger dependence on the hadronization prescription on the NS than on the AS. The colorless prescription generally produces a more pronounced NS peak than the colored and hybrid prescriptions, with the differences particularly visible for associated particles above $1$~\gevc. Although the calculations generally underestimate the measured correlation strength near $\delphi=0$, the colorless prescription lies closer to the measured central values in most momentum intervals. The relative differences among the three prescriptions become smaller at higher trigger momentum. On the AS, the three prescriptions produce similar correlation shapes but tend to underestimate the measured correlation strength across the investigated associated-particle transverse-momentum intervals. The associated yields and peak widths are examined separately to further investigate the sensitivity of these correlations to hadronization.

The NS associated yields, shown in the upper panels of Figure~\ref{fig:Dh_pp_ns}, increase with \pttD for all three hadronization prescriptions, consistent with the ALICE measurements. For $\pta>0.3$~\gevc, the colorless prescription gives the largest yield, while the colored and hybrid results are close to each other. The colorless prescription generally provides a better description of the measured yields, particularly for associated particles above $1$~\gevc. For $0.3<\pta<1$~\gevc, the differences among the three prescriptions are smaller. However, all three prescriptions underestimate the measured yields in the highest trigger-momentum interval. The increase in associated yields with \pttD can be understood in terms of the larger energy available for particle production in higher-energy parton showers. Since both colored and colorless hadronization employ Lund string fragmentation, the differences between their predictions indicate that the construction of strings influences the production of particles accompanying the \dz meson.

The AS associated yields, shown in the upper panels of Figure~\ref{fig:Dh_pp_as}, also increase with \pttD, with smaller differences among the three hadronization prescriptions compared to the NS. For $\pta>0.3$~\gevc, all three prescriptions underestimate the measured yields at low and intermediate \pttD but approach the measurements in the highest trigger interval. For $0.3<\pta<1$~\gevc, the calculated yields increase more rapidly with \pttD than the measured yields and exceed the measured central values at high trigger momentum. In contrast, the yields for $1<\pta<2$ and $2<\pta<3$~\gevc are underestimated, with the colorless prescription generally giving a slightly better description of the measurements. This suggests that the calculations produce relatively more soft particles and fewer high-momentum particles on the AS at high \pttD. The small differences among the three prescriptions make it difficult to favor a particular hadronization prescription based on the AS yields.

The NS peak widths, shown in the lower panels of Figure~\ref{fig:Dh_pp_ns}, generally decrease with increasing \pttD, consistent with the ALICE measurements. For $0.3<\pta<1$~\gevc, the hybrid prescription gives broader NS peaks at low and intermediate \pttD, whereas the colorless prescription generally gives the broadest peaks for associated particles above $1$~\gevc. The colored prescription generally produces narrower peaks and provides a better description of the measured widths. Interestingly, this differs from the NS yields, for which the colorless prescription generally gives better agreement with the measurements. The decrease in NS widths with \pttD is consistent with the stronger collimation of fragmentation products at higher parton momentum. The changing hierarchy of the widths with \pta shows that the angular distribution of soft and harder associated particles is affected differently by the hadronization prescriptions. These differences may arise from the treatment of color connections and quark recombination, although their individual effects cannot be separated in the present study.

The AS peak widths, shown in the lower panels of Figure~\ref{fig:Dh_pp_as}, also decrease with increasing \pttD. At low trigger momentum, the hybrid prescription generally gives the broadest peaks, followed by the colored and colorless prescriptions. The differences among the three prescriptions become smaller at higher trigger momentum. The colorless prescription provides a better description of the measured widths in most momentum intervals, although all three prescriptions generally overestimate the measured widths. The AS widths depend on both the angular separation between the trigger and recoil partons and the fragmentation of these partons. The overestimation of the AS widths across all three prescriptions suggests that changing the hadronization prescription alone is insufficient to describe the measured angular distributions.

\subsubsection{Charm fragmentation in pp: \texorpdfstring{\Lc--h}{Lambda-c-h}}

\begin{figure*}[!tp]
    \centering
    \includegraphics[width=0.95\linewidth]{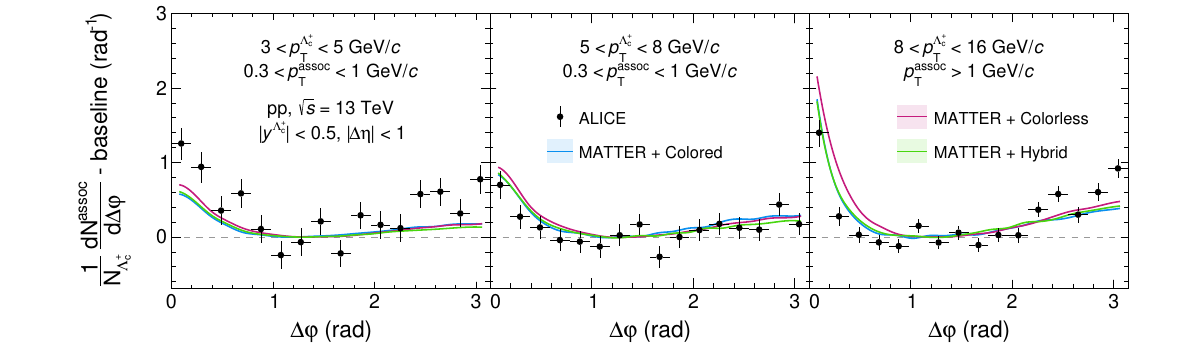}
    \caption{Baseline-subtracted per-trigger \Lc--hadron azimuthal correlations in pp collisions at $\sqs=13$~\tev for the indicated \ptLc and \pta intervals. JETSCAPE calculations with colored, colorless and hybrid hadronization are compared with ALICE measurements~\cite{ALICE:2025LambdaC}.}
    \label{fig:Lc_h_correlations}
\end{figure*}

\begin{figure*}[!tp]
    \centering
    \includegraphics[width=0.95\linewidth]{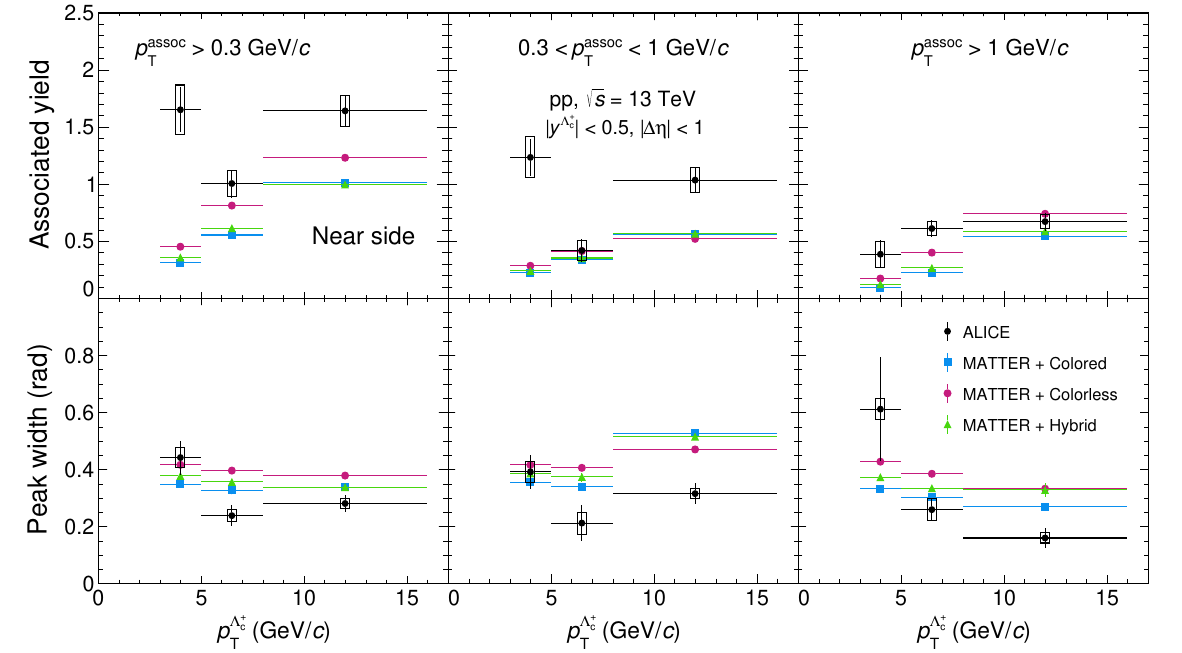}
    \caption{Near-side associated yields (top) and peak widths (bottom) of \Lc--hadron correlations versus \ptLc in pp collisions at $\sqs=13$~\tev for the indicated \pta selections. JETSCAPE calculations with colored, colorless and hybrid hadronization are compared with ALICE measurements~\cite{ALICE:2025LambdaC}.}
    \label{fig:lc_h_ns_yield}
\end{figure*}

Figure~\ref{fig:Lc_h_correlations} shows representative baseline-subtracted \Lc--hadron azimuthal-correlation distributions in pp collisions at $\sqs=13$~\tev. The results are presented for the trigger intervals $3<\ptLc<5$, $5<\ptLc<8$, and $8<\ptLc<16$~\gevc, with the corresponding associated-particle selections indicated in the panels. All three hadronization prescriptions produce the characteristic NS and AS correlation structures.

For $3<\ptLc<5$~\gevc and $0.3<\pta<1$~\gevc, the calculations underestimate the measured correlation strength near the NS and AS peaks. For $5<\ptLc<8$~\gevc in the same associated-momentum interval, the agreement with the overall correlation shape improves, although the calculated NS peak is higher than the measured central values close to $\delphi=0$. For $8<\ptLc<16$~\gevc and $\pta>1$~\gevc, the calculations give a pronounced NS peak and tend to underestimate the measured correlation strength near $\delphi=\pi$. The comparison of the three selected distributions also shows that the differences among the hadronization prescriptions are more visible on the NS than on the AS.

\begin{figure*}[!tp]
    \centering
    \includegraphics[width=0.95\linewidth]{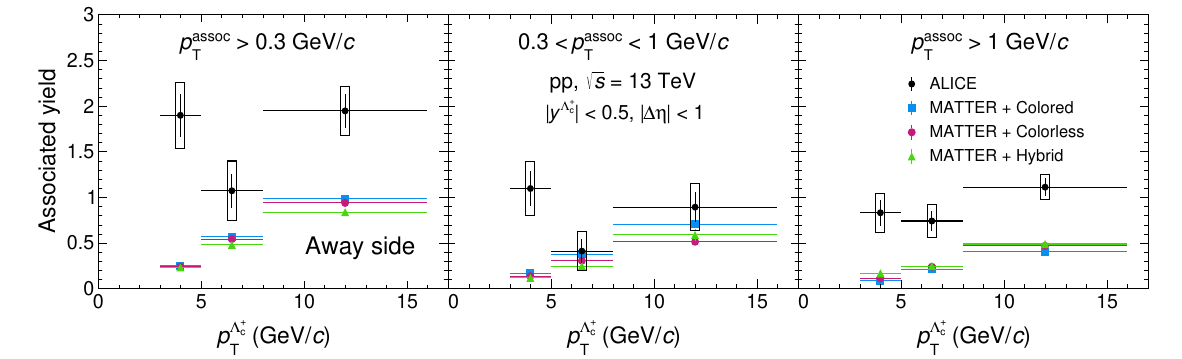}
    \caption{Away-side associated yields of \Lc--hadron correlations versus \ptLc in pp collisions at $\sqs=13$~\tev for the indicated \pta selections. JETSCAPE calculations with colored, colorless and hybrid hadronization are compared with ALICE measurements~\cite{ALICE:2025LambdaC}.}
    \label{fig:lc_h_as_yield}
\end{figure*}

\begin{figure*}[!tp]
    \centering
    \includegraphics[width=\linewidth]{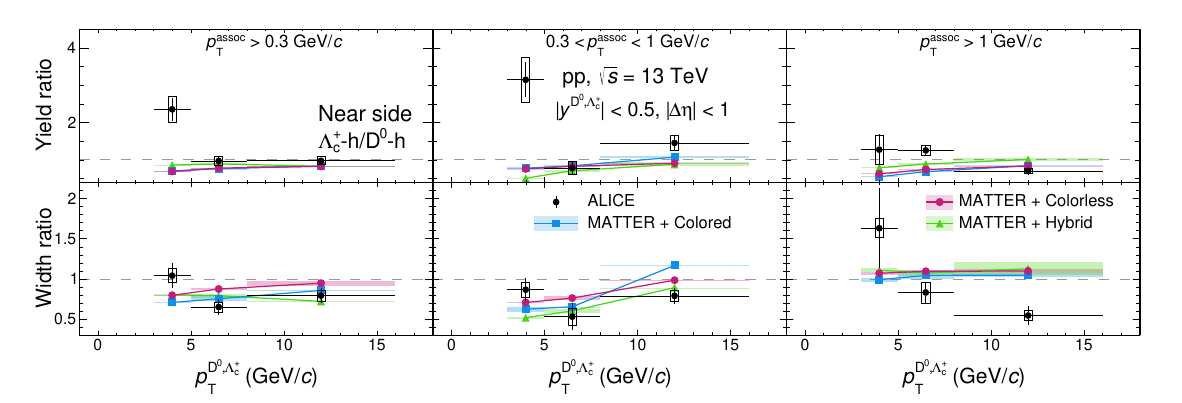}
    \caption{Near-side associated-yield (top) and peak-width (bottom) ratios of \Lc--hadron to \dz--hadron correlations versus trigger \pt in pp collisions at $\sqs=13$~\tev for the indicated \pta selections. JETSCAPE calculations with colored, colorless and hybrid hadronization are compared with ALICE measurements, which use an average over D-meson species as the reference~\cite{ALICE:2021kpy,ALICE:2025LambdaC}.}
    \label{fig:lc_to_d0_ratio}
\end{figure*}

The model separation on the NS is most evident close to $\delphi=0$, where the colorless prescription generally gives the largest correlation strength. The colored and hybrid results are closer to one another, while the AS distributions show relatively little dependence on the hadronization prescription. The experimental uncertainties, particularly for the \Lc trigger selections, limit the discrimination among the calculations using the correlation distributions alone.

The NS associated yields and peak widths extracted from the correlation distributions are shown in Figure~\ref{fig:lc_h_ns_yield}. The calculated NS associated yields increase with \ptLc for all three associated-particle momentum selections. Similar to the \dz--hadron correlations, the colorless prescription generally gives larger associated yields than the colored and hybrid prescriptions, particularly for $\pta>0.3$ and $\pta>1$~\gevc. The colorless prescription generally provides a better description of the measured yields. However, all three prescriptions underestimate the yields in the lowest trigger-momentum interval. For $0.3<\pta<1$~\gevc, the measured central values show a nonmonotonic dependence on \ptLc, which is not reproduced by the calculations. The agreement improves for $\pta>1$~\gevc at higher trigger momentum. The largest discrepancies are observed for soft associated particles accompanying low-momentum \Lc triggers.

\begin{figure*}[!tp]
    \centering
    \begin{minipage}[t]{0.49\textwidth}
        \centering
        \includegraphics[width=\linewidth]{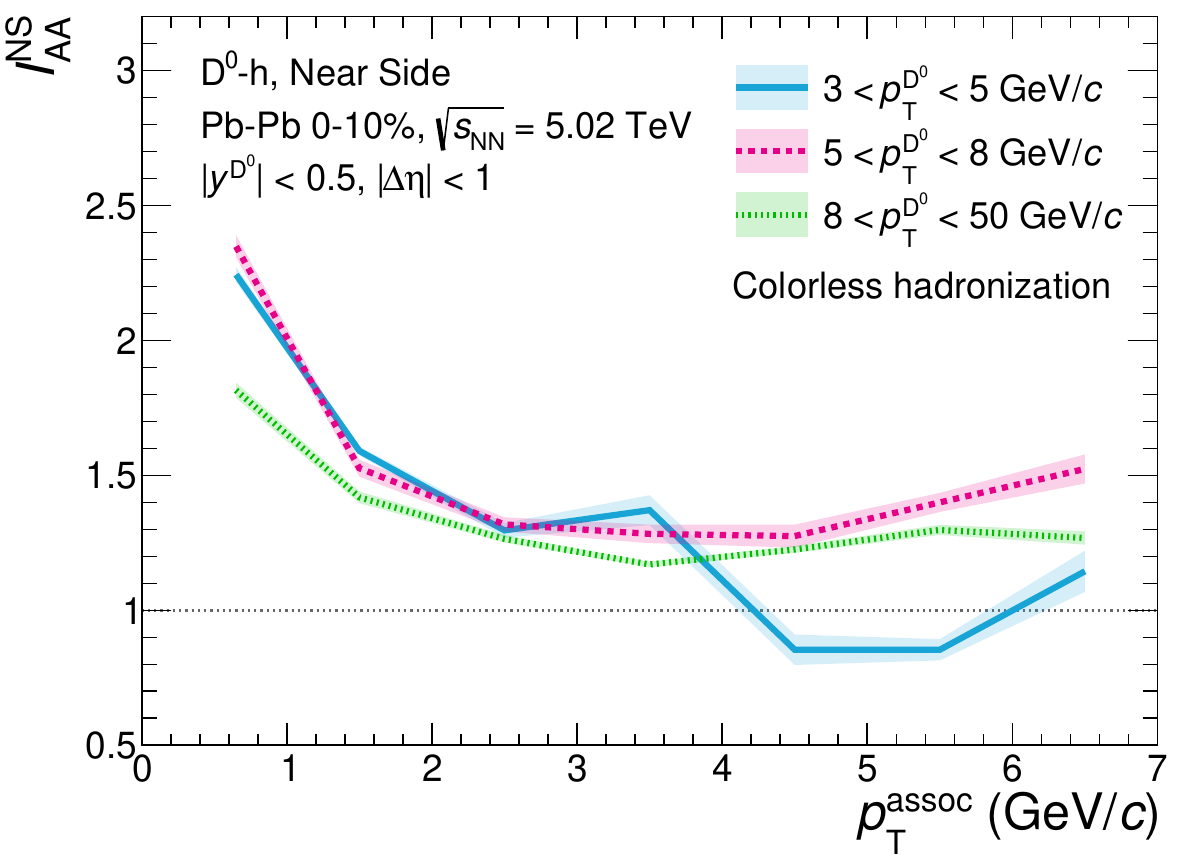}
    \end{minipage}\hfill
    \begin{minipage}[t]{0.49\textwidth}
        \centering
        \includegraphics[width=\linewidth]{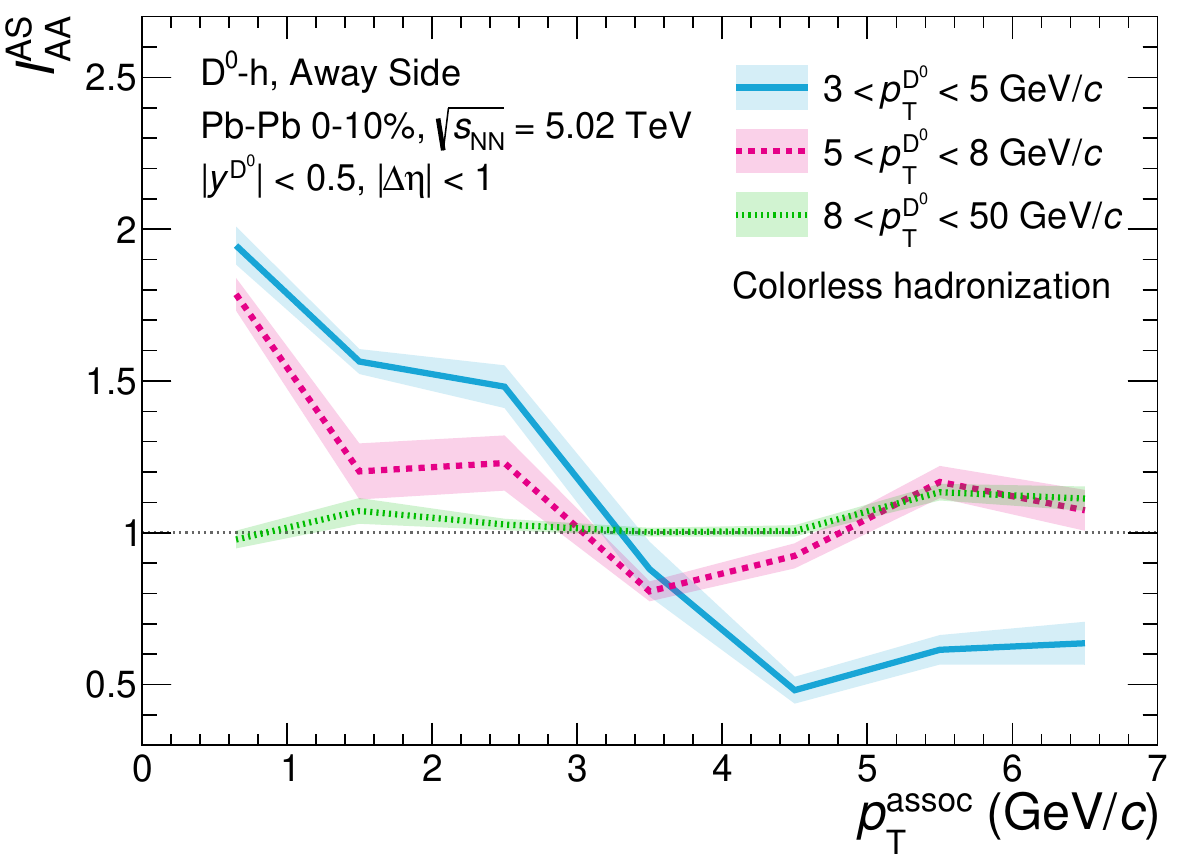}
    \end{minipage}
    \caption{Near-side (left) and away-side (right) $I_{\mathrm{AA}}$ for \dz--hadron correlations versus \pta in 0--10\% central Pb--Pb collisions at $\sqsn=5.02$~\tev relative to pp collisions at the same energy, for the indicated \pttD intervals. JETSCAPE calculations use colorless hadronization. Bands represent statistical uncertainties.}
    \label{fig:iaa_colorless}
\end{figure*}

The calculated NS peak widths exhibit a relatively weak dependence on \ptLc for $\pta>0.3$ and $\pta>1$~\gevc, in contrast to the more pronounced decrease observed for \dz--hadron correlations. For $0.3<\pta<1$~\gevc, the calculated widths increase in the highest trigger-momentum interval. The colorless prescription generally gives broader NS peaks at low and intermediate trigger momentum, while the colored prescription gives narrower peaks. For $\pta>1$~\gevc, the colorless prescription lies closer to the measured width in the lowest trigger interval, whereas the colored prescription gives better agreement at higher trigger momentum. However, none of the prescriptions reproduces the strong decrease in the measured central values with \ptLc. These observations suggest that the description of the angular distribution accompanying charm-baryon formation depends on both the trigger momentum and the hadronization prescription.

The AS associated yields, shown in Figure~\ref{fig:lc_h_as_yield}, increase with \ptLc for all three hadronization prescriptions. The colored prescription gives slightly larger yields for $\pta>0.3$ and $0.3<\pta<1$~\gevc, whereas the hybrid prescription gives larger yields for $\pta>1$~\gevc. All three prescriptions underestimate the measured central values, with the largest relative discrepancy observed in the lowest trigger-momentum interval. The small differences among the prescriptions compared to their deviations from the measurements indicate that changing the hadronization prescription alone is insufficient to describe the AS particle production accompanying \Lc triggers.

Figure~\ref{fig:lc_to_d0_ratio} shows the ratios of the NS associated yields and peak widths obtained with \Lc and \dz triggers. In the lowest trigger-momentum interval, the measured yield ratios reach approximately two to three for the inclusive and low-\pta selections, whereas all three prescriptions predict ratios below unity. Although the hybrid prescription includes quark recombination and gives a larger inclusive yield ratio at low trigger momentum, it does not reproduce the enhancement observed in the measurements. For $0.3<\pta<1$~\gevc, the colored prescription generally gives yield ratios closer to the measured central values than the hybrid prescription, whereas for $\pta>1$~\gevc the hybrid prescription gives closer agreement in the two lower trigger-momentum intervals. The calculated ratios approach unity at higher trigger momentum, where the agreement with the measurements improves in several associated-momentum selections. The larger measured yields accompanying low-momentum \Lc triggers indicate differences in particle production associated with charm-baryon and charm-meson formation that are not reproduced by the present calculations. Together with the underestimation of the inclusive \LcOverDz production ratio discussed in Section~\ref{subsec:charm_production}, these results highlight limitations in the description of charm-baryon production and its associated particle production.

The NS peak-width ratios provide complementary information on the angular distribution of particles accompanying charm baryons and mesons. For $\pta>1$~\gevc, all three prescriptions give width ratios close to unity with a weak dependence on the trigger momentum, whereas the measured central values decrease from above unity to below unity with increasing trigger momentum. In interpreting the yield and width ratios, it should be noted that the experimental reference is an average over D-meson species, whereas the calculations use \dz mesons alone.

The comparison of \dz--hadron and \Lc--hadron correlations shows that no single hadronization prescription simultaneously describes the associated yields and peak widths across the investigated momentum ranges. The discrepancies observed for \Lc triggers further highlight the need for an improved description of particle production accompanying charm-baryon formation. These observables provide complementary constraints on the modeling of charm-quark fragmentation and hadronization.

\subsection{Medium modification of D$^{0}$--hadron correlations in Pb--Pb collisions}

The modification of the per-trigger \dz--hadron associated yields
is quantified by $I_{\mathrm{AA}}$, defined in Eq.~\eqref{eq:IAA},
separately for the NS and AS peaks.
The pp reference is evaluated at the same collision energy and
with the corresponding trigger and associated-particle selections.
Figure~\ref{fig:iaa_colorless} shows $I_{\mathrm{AA}}$ as a
function of \pta for three \dz trigger intervals in $0$--$10\%$
central Pb--Pb collisions using colorless hadronization.

The NS ratios in the left panel of Figure~\ref{fig:iaa_colorless} reach
approximately $2$--$2.3$ in the lowest \pta interval, with a
larger enhancement for the two lower \dz trigger selections than
for $8<\pttD<50$~\gevc. The enhancement decreases rapidly up to
$\pta\approx2.5$~\gevc. At larger \pta, the ratios for the two
higher trigger intervals remain moderately above unity, whereas
the $3<\pttD<5$~\gevc result falls below unity around
$\pta=4$--$6$~\gevc before recovering in the highest associated-momentum
interval. Thus, the relative NS enhancement is concentrated
at low associated momentum and shows a modest dependence on \pttD.

The AS results in the right panel of Figure~\ref{fig:iaa_colorless} exhibit
a stronger trigger-momentum dependence. For $3<\pttD<5$~\gevc,
$I_{\mathrm{AA}}^{\mathrm{AS}}$ decreases from approximately two
at the lowest \pta to about $0.5$ around $\pta=4$--$5$~\gevc,
remaining suppressed at higher associated momenta. The
$5<\pttD<8$~\gevc result also shows an enhancement at low \pta,
followed by a smaller suppression at intermediate \pta and a
return toward unity at larger momentum. By contrast,
$I_{\mathrm{AA}}^{\mathrm{AS}}$ stays close to unity across
the investigated \pta range for $8<\pttD<50$~\gevc.
The two higher trigger intervals therefore yield comparable
AS ratios at high \pta but differ substantially in the
soft associated-particle region.

These trends suggest that the softer associated-particle component
is especially sensitive to the selected \dz trigger momentum.
Within the MATTER+LBT framework, medium-modified shower evolution,
induced radiation, and recoiling partons can change the associated
momentum distribution~\cite{Fan:2022,Cao:2016}. Medium-induced energy
loss can also alter the sample of \dz triggers selected within a
given final-state transverse-momentum interval, introducing differences
in the underlying hard-scattering kinematics between pp and Pb--Pb
collisions~\cite{Renk:2012ve}. An LBT study of parton-triggered recoil jets has
demonstrated that such trigger-selection effects can modify the
per-trigger recoil yield ratio, even in the presence of recoil-jet
quenching~\cite{He:2024RecoilIAA}. Consequently, an AS
$I_{\mathrm{AA}}$ close to unity does not necessarily imply negligible
medium modification of the recoiling partonic shower.

A qualitatively related associated-momentum dependence has been
reported by ALICE in heavy-flavor decay electron--hadron
correlations~\cite{ALICE:HFeIAA2026}. The measurement shows a hint
of NS enhancement at low \pta and AS suppression
to approximately $0.5$ for $\pta>4$~\gevc. In contrast to the
lower-\pttD predictions here, the measured AS yield at
low \pta is consistent with unity. This comparison remains
qualitative because the experimental triggers are electrons
from charm- and beauty-hadron decays, rather than prompt \dz
mesons, and the NS enhancement has limited statistical
significance.

\begin{figure}[!tbp]
    \centering
    \includegraphics[width=\linewidth]{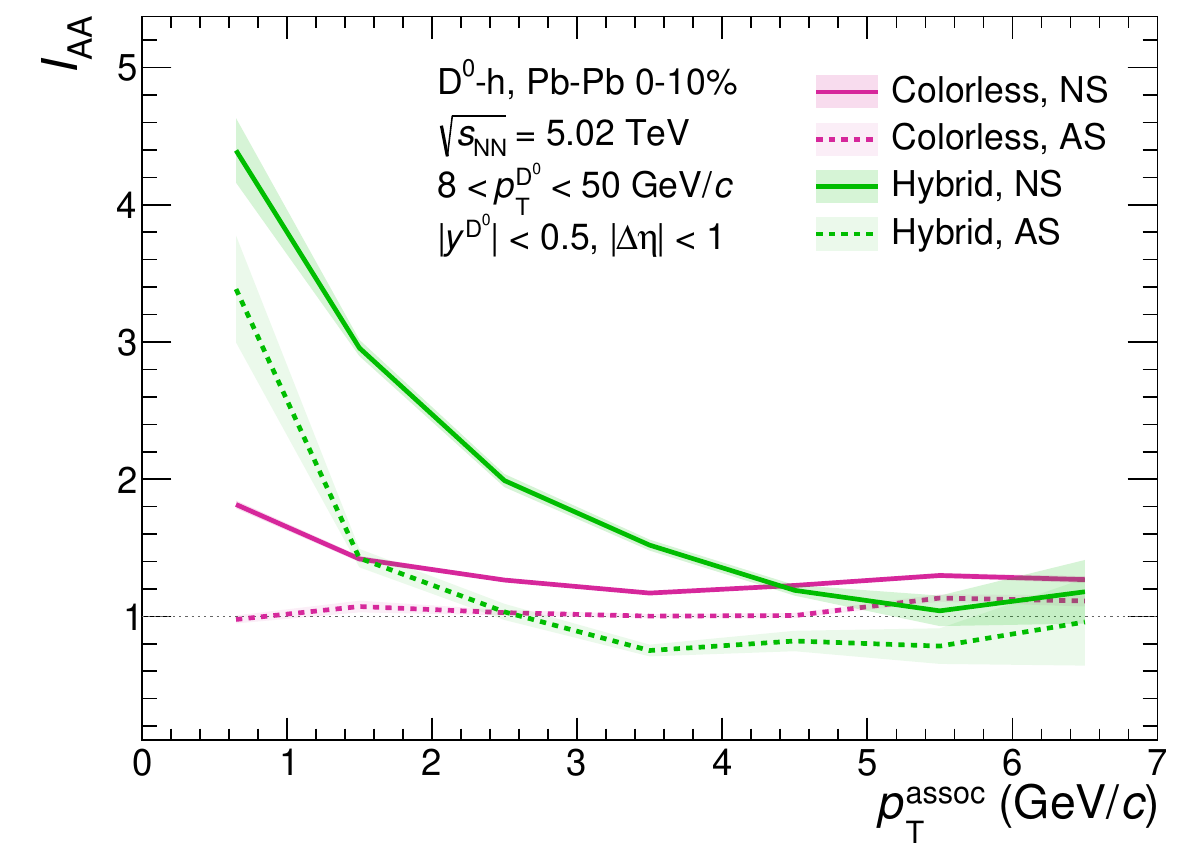}
    \caption{Near-side (solid) and away-side (dotted) $I_{\mathrm{AA}}$ for \dz--hadron correlations versus \pta in 0--10\% central Pb--Pb collisions at $\sqsn=5.02$~\tev relative to pp collisions at the same energy, for $8<\pttD<50$~\gevc. JETSCAPE calculations use colorless (magenta) and hybrid (green) hadronization. Bands represent statistical uncertainties.}
    \label{fig:iaa_hybrid_colorless}
\end{figure}

To examine the hadronization dependence, Figure~\ref{fig:iaa_hybrid_colorless}
compares colorless and hybrid calculations for $8<\pttD<50$~\gevc. On the NS, the hybrid prediction reaches
$I_{\mathrm{AA}}^{\mathrm{NS}}\approx4.4$ in the lowest \pta
interval, compared with approximately $1.8$ for colorless
hadronization. The hybrid enhancement decreases rapidly with
increasing \pta, and the two results become comparable around
$\pta=4$--$5$~\gevc. A stronger difference is also visible on
the AS: the colorless ratio remains close to unity,
whereas the hybrid ratio decreases from approximately $3.4$
at low \pta to values below unity at intermediate momentum,
approaching unity again in the highest associated-momentum bin.
Thus, unlike the nearly flat colorless AS prediction,
the hybrid calculation retains a pronounced \pta dependence
even for the highest \dz trigger interval. Its suppression
at intermediate and higher associated momentum is qualitatively
in the direction of the ALICE result discussed above, although
the large soft enhancement is not established by that measurement.

The stronger low-\pta modification in the hybrid calculation
indicates sensitivity to the treatment of the final shower partons.
Hybrid hadronization supplements fragmentation with recombination
among shower partons~\cite{Han:2016uhh}. Differences in how shower partons combine
into hadrons can alter the momentum
distribution of associated particles.

\section{Summary}
\label{sum}

In this work, we have presented a systematic investigation of charm-hadron azimuthal correlations and their medium modifications within the JETSCAPE framework. We study associated yields and peak widths of \dz--hadron and \Lc--hadron correlations in pp collisions at $\sqs=13$~\tev and the medium modification of \dz--hadron associated yields ($I_{\mathrm{AA}}$) in 0--10\% central Pb--Pb collisions at $\sqsn=5.02$~\tev. Complementary investigations of the \LcOverDz production ratio and charm-hadron nuclear modification factors provide additional constraints on charm-quark hadronization and energy loss.

The predicted \dz--hadron $I_{\mathrm{AA}}$ exhibits distinct near-side and away-side modification patterns. Colorless hadronization predicts a near-side enhancement concentrated at low \pta, with a modest dependence on trigger momentum. On the away side, enhancement at low \pta is followed by suppression at higher \pta for low-momentum triggers, whereas $I_{\mathrm{AA}}$ remains close to unity for high-momentum triggers. For $8<\pttD<50$~\gevc, hybrid hadronization predicts near-side and away-side $I_{\mathrm{AA}}$ values of approximately 4.4 and 3.4 at the lowest \pta, compared with 1.8 and unity for colorless hadronization. Furthermore, the hybrid prescription predicts a transition from enhancement to suppression with increasing \pta on the away side. These differences, obtained with identical MATTER+LBT partonic evolution, demonstrate the sensitivity of medium-modified correlations to hadronization. Trigger-selection effects and the absence of hadronization of the hydrodynamic soft sector should be considered when interpreting these predictions.

In pp collisions, the comparison of colored, colorless, and hybrid hadronization shows that near-side correlations are more sensitive to the hadronization prescription than away-side correlations. Although both colored and colorless hadronization employ Lund string fragmentation, the colorless prescription generally better describes the near-side associated yields for both charm-hadron species, whereas the colored prescription better describes the near-side \dz--hadron peak widths. The overestimation of away-side \dz--hadron peak widths across all three prescriptions suggests that changing hadronization alone is insufficient to describe the measured angular distributions.

For the near-side associated-yield ratios of charm-baryon to charm-meson triggers, the colored prescription generally gives closer agreement than the hybrid prescription for $0.3<\pta<1$~\gevc, whereas the hybrid prescription gives closer agreement for $\pta>1$~\gevc in the two lower trigger-momentum intervals. However, none of the investigated prescriptions reproduces the enhanced soft near-side associated yields measured for low-momentum charm-baryon triggers relative to charm-meson triggers~\cite{ALICE:2025LambdaC}. Together with the underestimation of the \LcOverDz production ratio in pp and Pb--Pb collisions, these findings highlight limitations in the description of charm-baryon formation and accompanying particle production. Differences between the hadronization prescriptions extend to the nuclear modification factors of \dz and \Lc. Despite identical partonic energy-loss modeling, hybrid hadronization gives stronger suppression of \dz mesons at intermediate and high \pt than colorless hadronization. A more pronounced hadronization dependence is observed for \Lc baryons, for which the hybrid prescription gives an enhancement at low \pt followed by strong suppression at higher \pt.

The combined investigation of inclusive production and azimuthal correlations demonstrates the complementary sensitivity of these observables to different aspects of charm-quark dynamics. In particular, the predicted dependence of \dz--hadron $I_{\mathrm{AA}}$ on trigger momentum and hadronization motivates future measurements in Pb--Pb collisions. Such measurements will provide additional constraints on the interplay between heavy-quark energy loss, parton-shower evolution, and hadronization within multistage theoretical frameworks.

\section*{Acknowledgment} 
S.K. acknowledges the financial support provided by the Council of Scientific and Industrial Research (CSIR) (File No.09/1022(0084)/2019-EMR-I), New Delhi. S.K. is also grateful to the authors of JETSCAPE. S.K. would like to thank Dr. Biplab Ghosh for his support in carrying out the simulations at RRCAT.

\medskip
\noindent\textbf{Data availability statement.} The numerical results are available from the corresponding author upon reasonable request.

\medskip
\noindent\textbf{Code availability statement.} The simulation configuration files and analysis scripts are available from the corresponding author upon reasonable request.

\medskip
\noindent\textbf{Competing interests.} The authors declare no competing interests.

 \end{document}